\documentclass[11pt,a4paper]{article}

\usepackage[T1]{fontenc}
\usepackage{lmodern}
\usepackage[utf8]{inputenc}
\usepackage{amsmath,amssymb,amsfonts,amsthm}
\usepackage{enumitem}
\usepackage{needspace}
\usepackage{microtype}
\usepackage[margin=26mm,top=25mm,bottom=28mm]{geometry}
\usepackage{hyperref}
\hypersetup{
  hidelinks,
  pdftitle={Permutation equivalence in families of binary and ternary two-zero cyclic codes},
  pdfauthor={Francisco-Javier Soto},
  pdfkeywords={Cyclic codes, permutation equivalence, cyclotomic cosets, defining exponents, power functions, CCZ equivalence}
}
\setlist[enumerate]{leftmargin=*,label=\textup{(\roman*)}}

\theoremstyle{plain}
\newtheorem{theorem}{Theorem}[section]
\newtheorem{proposition}[theorem]{Proposition}
\newtheorem{lemma}[theorem]{Lemma}
\newtheorem{corollary}[theorem]{Corollary}
\newcommand{\F}{\mathbb{F}}
\newcommand{\Z}{\mathbb{Z}}

\title{\bfseries Permutation equivalence in families of\\
  binary and ternary two-zero cyclic codes}
\author{Francisco-Javier Soto\\[0.6ex]
  \small Departamento de Matem\'atica Aplicada y Ciencias de la Computaci\'on\\
  \small Universidad de Cantabria, Santander, Cantabria, Spain\\
  \small \href{mailto:fjavier.soto@unican.es}{\texttt{fjavier.soto@unican.es}}}
\date{}

\begin{document}

\maketitle

\begin{abstract}
For odd $m\ge5$, we classify three families of optimal ternary two-zero cyclic codes of length $3^m-1$ up to permutation equivalence.
Wang and Wu defined the first two families using sums and differences of powers of three, respectively.
Under the index conditions of Zhao, Luo and Sun, we show that these families have no class in common and count the classes in each, obtaining a total of $(3m^2-8m+9)/4$ for prime $m$.
Zha and Hu's family shares one class with the first and $\varphi(m)/2$ with the second, where $\varphi$ is Euler's totient function.
The number of additional classes, $(m-1-\varphi(m))/2$, is positive precisely when $m$ is composite.
For odd $m\ge5$, we fix a primitive element $\alpha\in\F_{2^m}$ and classify the binary cyclic codes of length $2^m-1$ with defining zeros $\alpha^a$ and $\alpha^b$, where $a$ and $b$ have binary weight one or two and lie in distinct cyclotomic cosets.
There are $(m^2-9)/8$ classes, and the only distinct equivalent codes are those defined by $(1,3)$ and $(3,9)$.
When $a$ and $b$ both have weight two, the unordered pair of their cosets characterizes the power permutation $x\mapsto x^{b/a}$ up to Carlet--Charpin--Zinoviev (CCZ) equivalence, with division modulo $2^m-1$.
In 2010, Boston and McGuire showed that the binary codes defined by $(1,11)$ and $(3,5)$ have the same weight distribution for odd $m$ and conjectured that they are inequivalent for every $m\ge9$.
We prove that for $m\ge5$ equivalence holds precisely in degrees five and seven, the two cases they observed, and give an explicit multiplier for each.

\end{abstract}

\section{Introduction}

Different choices of parameters in a construction of cyclic codes may give the same code or codes that differ only in the order of their coordinates.
Determining when this happens is necessary both to count the codes up to permutation equivalence and to compare a construction with earlier ones.
Equivalent codes have the same weight distribution, but the converse can fail even for binary cyclic codes with two defining zeros, as Boston and McGuire observed in extension degree nine~\cite[Section~6]{BostonMcGuire2010}.

Given a primitive $n$th root of unity $\alpha$, we say that a cyclic code of length $n$ has \emph{defining exponents} $(a,b)$ if the roots of its generator polynomial are $\alpha^a$, $\alpha^b$ and their conjugates over the base field.
For each unit $u$ modulo $n$, the coordinate permutation $i\mapsto ui$ is called a \emph{multiplier} and sends the defining exponents $(a,b)$ to $(u^{-1}a,u^{-1}b)$.
Huffman, Job and Pless studied these permutations for cyclic objects and codes, and their example of binary duadic codes of length~49 shows that other permutations are sometimes necessary~\cite[Example~3.1]{HuffmanJobPless1993}.
Guenda and Gulliver studied permutation groups of cyclic codes and equivalence of cyclic and quasi-cyclic codes~\cite{GuendaGulliver2013,GuendaGulliver2017}.
For cyclic codes whose length is coprime to the characteristic of the field, Muzychuk constructed sets of permutations sufficient to test equivalence~\cite{Muzychuk2015}, while Dobson studied equivalences that also allow coordinates to be rescaled~\cite{Dobson2015}.
Further criteria and algorithms for permutation and monomial equivalence appear in~\cite{AydinLambrinosVandenBerg2019,AydinVandenBerg2023,DastbastehLisonek2023}.

Consider two primitive two-zero codes of length $p^m-1$ over a prime field $\F_p$, where $m\ge2$.
If each code has two distinct nonzero defining cosets and a defining exponent coprime to the length, we can decide equivalence by comparing power functions.
Carlet, Charpin and Zinoviev introduced a construction of binary linear codes from functions fixing zero~\cite[Section~3.2]{CarletCharpinZinoviev1998}.
Yoshiara characterized Carlet--Charpin--Zinoviev (CCZ) equivalence for binary almost perfect nonlinear (APN) power functions in extension degree at least three~\cite[Theorem~1]{Yoshiara2016}, and Dempwolff extended the characterization to power functions over arbitrary finite fields~\cite{Dempwolff2018,Dempwolff2022Correction}.
We normalize the two pairs of defining exponents to $(1,s)$ and $(1,t)$.
In Section~\ref{sec:criterion} we show that a permutation equivalence of the codes induces a linear isomorphism between the spans of the graphs of $x^s$ and $x^t$.
Extending this isomorphism to the ambient space gives CCZ equivalence of the power functions.
By Dempwolff's theorem, we must therefore have $t\equiv sp^j$ or $st\equiv p^j$ modulo the code length for some $0\le j<m$.
Conversely, in either case a multiplier takes one code onto the other.

We solve these congruences for ternary and binary families in every odd extension degree at least five.
The proofs compare digit positions and account for carries, as in Yoshiara's work on equivalence of binary power functions~\cite[Section~6]{Yoshiara2016}.

The three ternary families we study consist of optimal cyclic codes with minimum distance four and redundancy $2m$.
Carlet, Ding and Yuan obtained codes with these parameters from perfect nonlinear mappings~\cite{CarletDingYuan2005}.
Ding and Helleseth~\cite{DingHelleseth2013} gave a minimum-distance criterion for codes defined by monomials and posed several problems concerning the choice of exponent.
Their Problem~7.12 was settled independently by Han and Yan~\cite[Theorem~3.4]{HanYan2019} and Liu, Cao and Lu~\cite{LiuCaoLu2020} (see also~\cite[p.~770]{WuYouZhaZhang2025}).
Bao and Zou~\cite[Section~3]{BaoZou2026} answered Problems~7.9 and~7.10 in the negative.
For further constructions with the same parameters, see~\cite{WuYouZhaZhang2025,LiLiHellesethDingTang2014,Zha2021,LiuDongLian2026}.

Yan and Han~\cite{YanHan2019} used Dempwolff's theorem to compare a ternary power function with earlier examples up to CCZ equivalence and studied the associated cyclic codes.
In Section~\ref{sec:ternary} we consider the two families of Wang and Wu~\cite{WangWu2016} defined by sums and differences of powers of three, respectively, under the index conditions of Zhao, Luo and Sun~\cite[Theorem~2]{ZhaoLuoSun2022}.
In both families the defining exponents are $1$ and an even integer, so only the first of the two congruences above can hold and equivalence amounts to equality of the codes.
Theorem~\ref{thm:ternary-classes} determines when two choices of indices give equivalent codes within either construction and shows that the two families have no common class.
In the first family the indices are determined up to independent changes of sign.
In the second they are determined up to simultaneous negation, except that all pairs $(s,-s)$ give the same code.
We then compare both families with a construction of Zha and Hu~\cite{ZhaHu2020}, also considered by Bao and Zou~\cite{BaoZou2026}.
Every class of this third family already occurs in one of the first two when the degree is prime, while Theorem~\ref{thm:zha-intersections} identifies and counts the additional classes in composite degree.

In the binary case, we take $m\ge5$ odd and consider codes of length $2^m-1$ whose two defining exponents each have one or two nonzero binary digits.
Carlet, Charpin and Zinoviev studied the minimum distance of the codes with two weight-two defining exponents~\cite[Proposition~6]{CarletCharpinZinoviev1998}.
Our collection includes the codes associated with the Gold power functions and, up to multiplier equivalence, those associated with the Kasami--Welch power functions.
Budaghyan, Carlet and Leander~\cite[Proposition~2]{BudaghyanCarletLeander2006} determined the CCZ-equivalence classes of the APN Gold functions (see also~\cite[Section~2 and Proposition~2\textup{(i)}]{Yoshiara2016}).
Representations of known APN power functions by fractions of low-weight exponents and compositions involving linear functions were studied by Budaghyan, Calderini, Carlet, Davidova and Kaleyski~\cite[Sections~II and~III]{BudaghyanEtAl2022}.
Ratios of weight-two exponents also occur in studies of sequences with five-valued cross-correlation~\cite{JohansenHelleseth2009,JohansenHellesethKholosha2009,LiuHarrisonLuo2014}.

In Section~\ref{sec:binary} we classify the whole binary collection and prove that distinct codes are pairwise inequivalent when both defining exponents have weight two.
The equivalence of the codes defined by $(1,3)$ and $(3,9)$ is the case $j=1$ of~\cite[Theorem~10\textup{(ii)}]{CarletCharpinZinoviev1998}.
We show that this is the only pair of distinct equivalent codes when the weight-one coset is also allowed (Theorem~\ref{thm:binary-all}).
Rif\`a and Zinoviev had previously proved that the codes with defining exponent pairs $(1,3)$ and $(1,5)$ are inequivalent~\cite[Theorem~2.5]{RifaZinoviev2026}.
Our classification also determines the CCZ-equivalence classes of power permutations whose exponents are ratios of weight-two exponents from distinct cosets, without assuming that the permutations are APN (Corollary~\ref{cor:ratio-ccz}).

Finally, we return to the binary codes with defining exponent pairs $(1,11)$ and $(3,5)$. Boston and McGuire proved that these codes have the same weight distribution in odd degree and conjectured inequivalence in every degree at least nine~\cite[Theorem~6 and Section~6]{BostonMcGuire2010}.
For odd $m\ge7$, multiplying the defining exponents $(1,11)$ by $3$ gives $(3,33)$, so both codes can be compared using the classification for two weight-two cosets.
In even degree, Boston and McGuire's formulas for the number of words of weight three distinguish the codes.
Corollary~\ref{cor:boston-mcguire} shows that among all degrees $m\ge5$ the codes are equivalent exactly in degrees five and seven, for which we give explicit multipliers.

\section{Code equivalence and exponent congruences}
\label{sec:criterion}

\subsection{Defining sets and normalization}

Let $p$ be a prime and $m\ge2$ an integer. Put $q=p^m$, $n=q-1$ and $F=\F_q$.
Fix a primitive element $\alpha$ of $F$.
For a cyclic code, the term \emph{primitive} refers to the length $p^m-1$. A defining zero may lie in a proper subgroup of $F^\times$.
All exponent congruences in this section are modulo $n$.

The \emph{$p$-cyclotomic coset} of $a$ modulo $n$ is
$$
 C_a=\{p^ja\pmod n : 0\le j<m\}.
$$
For nonzero residues $a,b$ with $C_a\ne C_b$, let $\mathcal C_{p,m}(a,b)$ be the \emph{two-zero cyclic code} over $\F_p$ with \emph{defining set} $C_a\cup C_b$~\cite[Section~3.1]{DastbastehLisonek2023}.
Its generator polynomial is the product of the minimal polynomials of $\alpha^a$ and $\alpha^b$ over $\F_p$.
Equivalently, $c=(c_i)_{i=0}^{n-1}$ belongs to this code precisely when
$$
 \sum_{i=0}^{n-1}c_i\alpha^{ai}=0,
 \qquad
 \sum_{i=0}^{n-1}c_i\alpha^{bi}=0.
$$
The degrees of the two minimal polynomials give the dimension~\cite[Chapter~7, Theorem~1\textup{(d)}]{MacWilliamsSloane1977}
\begin{equation}\label{eq:dimension}
 \dim_{\F_p}\mathcal C_{p,m}(a,b)=n-|C_a|-|C_b|.
\end{equation}
If $a$ is a unit, then $|C_a|=m$, since the order of $p$ modulo $p^m-1$ is $m$.
The other coset may have fewer than $m$ elements.

We write $C\simeq D$ if a coordinate permutation maps $C$ onto $D$, and throughout the paper equivalence of codes means \emph{permutation equivalence}.
For a unit $u$ modulo $n$, we denote the multiplier $i\mapsto ui$ by $\mu_u$.
Since $\mu_u(c(X))\equiv c(X^u)\pmod{X^n-1}$, it multiplies the defining set by $u^{-1}$.
In particular, if $a$ is a unit, then
\begin{equation}\label{eq:normalization}
 \mu_a\bigl(\mathcal C_{p,m}(a,b)\bigr)=\mathcal C_{p,m}(1,ba^{-1}).
\end{equation}
We call a code of the form $\mathcal C_{p,m}(1,s)$ \emph{normalized}.

\subsection{The criterion from power-function equivalence}

For a nonzero residue $s$, we take its representative in $\{1,\ldots,n-1\}$ when evaluating $x^s$ on $F$, and set $0^s=0$.
The graph of this function is
$$
 \Gamma_s=\{(x,x^s) : x\in F\}.
$$
Two functions on $F$ are \emph{CCZ-equivalent} if an $\F_p$-affine permutation of $F^2$ takes the graph of one onto the graph of the other~\cite{CarletCharpinZinoviev1998,Dempwolff2018}.
For nonzero residues $s,t$, Dempwolff's classification theorem~\cite[Theorem~1.1]{Dempwolff2018} states that $x^s$ and $x^t$ are CCZ-equivalent precisely when there is an integer $0\le j<m$ such that
\begin{equation}\label{eq:dempwolff}
 t\equiv sp^j\pmod n
 \qquad\text{or}\qquad
 st\equiv p^j\pmod n.
\end{equation}
The theorem applies even when an exponent is not coprime to $n$. Dempwolff's correction repairs Lemma~2.13 and leaves the main theorem unchanged~\cite{Dempwolff2022Correction}.

To apply Dempwolff's theorem, we use the nonzero points of the graph as columns of a parity-check matrix, as in the binary construction of~\cite[Theorem~5, Eq.~(16)]{CarletCharpinZinoviev1998}.
Dastbasteh and Lison{\v e}k~\cite[Definition~3.1 and Lemma~3.7]{DastbastehLisonek2023} describe the effect of a coordinate permutation on a parity-check matrix with $n-k$ rows for an $[n,k]$ code.
Here the second defining coset may have fewer than $m$ elements, so we work directly with the column spans.

\begin{proposition}\label{prop:criterion}
Let $s,t$ be nonzero modulo $n$, with $C_s\ne C_1$ and $C_t\ne C_1$.
Then
$$
 \mathcal C_{p,m}(1,s)\simeq \mathcal C_{p,m}(1,t)
 \quad\Longleftrightarrow\quad
 t\in C_s\ \text{or}\ st\in C_1.
$$
These conditions are also equivalent to CCZ equivalence of $x^s$ and $x^t$.
Whenever they hold, the two codes are multiplier-equivalent.
\end{proposition}
\begin{proof}
Choose an $\F_p$-basis of $F$ and index the coordinates by $x=\alpha^i\in F^\times$.
Let $H_s$ be the matrix whose column indexed by $x$ is the coordinate vector of $h_s(x)=(x,x^s)\in F^2$.
The defining zeros give $\ker H_s=\mathcal C_{p,m}(1,s)$.
By~\eqref{eq:dimension}, $H_s$ has rank $m+|C_s|$, which may be smaller than $2m$.

If a coordinate permutation $\pi$ carries this code to $\mathcal C_{p,m}(1,t)$, its permutation matrix $P$, acting on column vectors, satisfies $\ker H_s=\ker(H_tP)$.
Since the kernels are equal, $H_sc\mapsto H_tPc$ is a well-defined linear isomorphism between the column spans.
Extending corresponding bases of the two column spans gives an $\F_p$-linear automorphism of $F^2$ that sends $h_s(x)$ to $h_t(\pi(x))$ for every $x\ne0$.
It fixes the origin and therefore maps $\Gamma_s$ onto $\Gamma_t$.
Dempwolff's theorem now implies~\eqref{eq:dempwolff}.

Conversely, if $t\in C_s$, the two defining sets coincide.
If $st\equiv p^j$, then $s$ and $t$ are units, and $\mu_{t^{-1}}$ sends the first code to the second since it takes $C_1\cup C_s$ to $C_t\cup C_{ts}=C_t\cup C_1$.
\end{proof}

If $s$ is not a unit, every normalized code equivalent to $\mathcal C_{p,m}(1,s)$ has its second exponent in $C_s$.
For a unit $s$, the possible second exponents form $C_s\cup C_{s^{-1}}$.

If each code has a unit defining exponent, we can normalize both by~\eqref{eq:normalization} and clear the denominators in Proposition~\ref{prop:criterion}.
Replacing $j$ by $-j$ modulo $m$ in the first alternative gives the two product congruences below.

\begin{corollary}\label{cor:product}
Let $a,c$ be units modulo $n$, and let $b,d$ be nonzero modulo $n$.
Assume that $C_a\ne C_b$ and $C_c\ne C_d$.
Then $\mathcal C_{p,m}(a,b)\simeq \mathcal C_{p,m}(c,d)$ if and only if, for some $0\le j<m$,
\begin{equation}\label{eq:products}
 bc\equiv adp^j\pmod n
 \qquad\text{or}\qquad
 bd\equiv acp^j\pmod n.
\end{equation}
\end{corollary}

\subsection{Translations of four-point sets}

The products in the next two sections expand into at most four signed powers of the characteristic.
When all four positions are distinct, we use the following observation to recover the indices.
In statements containing $\pm$, the signs are independent unless simultaneous signs are specified.

\begin{lemma}\label{lem:four-points}
Let $m$ be an odd positive integer and let $u,v,s,t\in\Z/m\Z$. Suppose that $\{0,u,v,u+v\}$ has four elements and is a translate of $\{0,s,t,s+t\}$.
Then either
$$
 s=\pm u,\quad t=\pm v,
 \qquad\text{or}\qquad
 s=\pm v,\quad t=\pm u.
$$
\end{lemma}
\begin{proof}
Exactly one of the three partitions of $\{0,u,v,u+v\}$ into two pairs has equal pair sums, namely
$$
 \bigl\{\{0,u+v\},\{u,v\}\bigr\}.
$$
Equality of the pair sums in either of the other two partitions would give $2u=0$ or $2v=0$, which is impossible for nonzero indices modulo an odd integer.
For each point, the differences to the two points in the other pair give one of
$$
 \{u,v\},\quad\{-u,v\},\quad\{u,-v\},\quad\{-u,-v\}.
$$
A translation preserves the partition and the differences. Applying this to the image of $0$ in a translation from $\{0,s,t,s+t\}$ onto $\{0,u,v,u+v\}$ shows that $\{s,t\}$ is one of the four pairs above, as claimed.
\end{proof}

\section{Equivalence classes in the ternary families}
\label{sec:ternary}

\subsection{The two constructions of Wang and Wu}

Throughout this section, $m\ge5$ is odd, $n=3^m-1$ and $M=n/2$, so $M$ is odd.
Congruences between defining exponents are modulo $n$, and we take indices in $\Z/m\Z$ unless we specify integer representatives.
For nonzero even residues $e,f$, Proposition~\ref{prop:criterion} gives
\begin{equation}\label{eq:ternary-even}
 \mathcal C_{3,m}(1,e)\simeq \mathcal C_{3,m}(1,f)
 \quad\Longleftrightarrow\quad C_e=C_f.
\end{equation}
Indeed, $ef$ is even, whereas every element of $C_1$ is odd. Thus equivalence here amounts to equality of the codes.
For a normalized ternary code with $|C_e|=m$, evenness of $e$ is one of the three conditions in the minimum-distance criterion of Ding and Helleseth~\cite[Theorem~4.1]{DingHelleseth2013}.

For $a\in\Z/m\Z$, put
$$
 P_a=3^a+1,\qquad D_a=3^a-1\qquad\text{in }\Z/n\Z.
$$
We use the representative $0\le a<m$ to evaluate $3^a$. In particular, $3^{-a}$ denotes the inverse of $3^a$ modulo $n$, since $3^m\equiv1\pmod n$.
We shall use the identities
\begin{equation}\label{eq:ternary-gcd}
 \gcd(P_a,n)=2,\qquad
 \gcd(D_a,n)=3^{\gcd(a,m)}-1.
\end{equation}
For nonzero indices, see~\cite[Lemma~2.5]{BaoZou2026}.
For $a=0$, the identities follow from $P_0=2$ and $D_0=0$.

Since $M$ is odd, each residue modulo $M$ has a unique even lift modulo $n=2M$.
If $\gcd(A,n)=2$ and $B$ is even, then
\begin{equation}\label{eq:even-solution}
 Ae\equiv B\pmod n\quad\Longleftrightarrow\quad
 (A/2)e\equiv B/2\pmod M.
\end{equation}
Since $A/2$ is a unit modulo $M$, there is exactly one even solution modulo $n$.
If $\gcd(B,n)=2$, this solution is coprime to $M$, so $\gcd(e,n)=2$ and $|C_e|=m$ by~\cite[Lemma~2.1]{DingHelleseth2013}.
Moreover, $\gcd(A,M)=1$, so multiplication by $A$ permutes the even residues modulo $n$.
Thus for even $x,y$ we may cancel $A$ from $Ax\equiv Ay\pmod n$, and likewise for any product of such factors.

For indices $s,t\in\Z/m\Z$ satisfying the respective conditions below, let $e^+_{s,t}$ and $e^-_{s,t}$ be the even solutions of
\begin{align}
 e^+_{s,t}P_s&\equiv P_t\pmod n,
 &\gcd(t-s,m)&=\gcd(t+s,m)=1,\label{eq:plus-family}\\
 e^-_{s,t}D_s&\equiv D_t\pmod n,
 &\gcd(s,m)&=\gcd(t,m)=\gcd(t-s,m)=1.\label{eq:minus-family}
\end{align}
By~\eqref{eq:ternary-gcd} and~\eqref{eq:even-solution}, each congruence has exactly one even solution, whose greatest common divisor with $n$ is two and whose cyclotomic coset therefore has size $m$.
Write
$$
 \mathcal C^+_{s,t}=\mathcal C_{3,m}(1,e^+_{s,t}),\qquad
 \mathcal C^-_{s,t}=\mathcal C_{3,m}(1,e^-_{s,t}).
$$
In the first family, either index may be zero provided the other is coprime to $m$.
In the second, we include $\gcd(s,m)=1$ so that every listed pair gives a solution.
Conversely, if a solution exists and $\gcd(t,m)=1$, then $\gcd(D_s,n)\mid\gcd(D_t,n)=2$, so $\gcd(s,m)=1$ by~\eqref{eq:ternary-gcd} (see also~\cite[Lemma~3]{WangWu2016}).

Wang and Wu introduced these congruences and identified earlier constructions among their special cases~\cite[Sections~3.1 and~3.2]{WangWu2016}.
By Zhao, Luo and Sun~\cite[Theorem~2]{ZhaoLuoSun2022}, both families have parameters $[n,n-2m,4]$ under the respective conditions in~\eqref{eq:plus-family} and~\eqref{eq:minus-family}.
The distance is optimal for this length and dimension by the sphere-packing bound~\cite[Section~IV]{DingHelleseth2013}.

\Needspace{6\baselineskip}
\begin{theorem}\label{thm:ternary-classes}
Let $m\ge5$ be odd. Take the index pairs in the two families as in~\eqref{eq:plus-family} and~\eqref{eq:minus-family}, respectively.
\begin{enumerate}
\item $\mathcal C^+_{s,t}\simeq\mathcal C^+_{u,v}$ if and only if $u=\pm s$ and $v=\pm t$.
\item $\mathcal C^-_{s,t}\simeq\mathcal C^-_{u,v}$ if and only if
$$
 (u,v)=(s,t),\qquad (u,v)=(-s,-t),
 \qquad\text{or}\qquad t=-s\ \text{and}\ v=-u.
$$
\item No code in the first family is equivalent to a code in the second.
\end{enumerate}
Let $\varphi$ be Euler's totient function.
The respective numbers of permutation-equivalence classes are
\begin{equation}\label{eq:separate-counts}
 \frac{\varphi(m)(\varphi(m)+2)}4,
 \qquad
 1+\frac{\varphi(m)}2
 \left(m\prod_{\substack{\ell\mid m\\\ell\ \mathrm{prime}}}
       \left(1-\frac2\ell\right)-1\right).
\end{equation}
Their union has
\begin{equation}\label{eq:ratio-count}
 1+\frac{\varphi(m)}4
 \left(\varphi(m)+2m\prod_{\substack{\ell\mid m\\\ell\ \mathrm{prime}}}
       \left(1-\frac2\ell\right)\right)
\end{equation}
classes. For prime $m$ this number is $(3m^2-8m+9)/4$.
\end{theorem}

If $\mathcal C^+_{s,t}\simeq\mathcal C^+_{u,v}$, then $e^+_{s,t}\equiv3^j e^+_{u,v}$ for some $j$ by~\eqref{eq:ternary-even}.
Multiplying by $P_sP_u$ and using~\eqref{eq:plus-family} gives $P_tP_u\equiv3^jP_vP_s$.
For the proof in Section~\ref{subsec:ternary-proof}, we therefore need to know to what extent the cyclotomic coset of $P_aP_b$ determines $a$ and $b$, and similarly for $D_aD_b$ and $D_aP_b$.

\subsection{Products and ternary expansions}

We use both ordinary ternary expansions and \emph{signed ternary words} $(c_0,\ldots,c_{m-1})\in\{-1,0,1\}^m$ representing $\sum_{i=0}^{m-1} c_i3^i$ modulo $n$.
In either case multiplication by $3^j$ shifts the digit positions by $j$ modulo $m$.

\begin{lemma}\label{lem:signed-words}
Let $h_i\in\{-2,-1,0,1,2\}$ for $0\le i<m$.
If $\sum_i h_i3^i\equiv0\pmod{3^m-1}$, then all $h_i$ are zero, all are two, or all are minus two.
Consequently, the only distinct signed ternary words representing the same residue are the constant words with entries $1$ and $-1$.
\end{lemma}
\begin{proof}
Write $h_i=c_i-d_i$ with $c_i,d_i\in\{-1,0,1\}$.
Adding one to each digit of both words gives ordinary ternary expansions of two congruent integers in $[0,3^m-1]$.
Either the expansions coincide or they represent the two endpoints, corresponding to the constant signed words with entries $1$ and $-1$.
\end{proof}

\Needspace{6\baselineskip}
\begin{lemma}\label{lem:ternary-products}
Let $m\ge5$ be odd, and take all indices modulo $m$.
\begin{enumerate}
\item For arbitrary $a,b,c,d$, we have $C_{P_aP_b}=C_{P_cP_d}$ if and only if, after possibly interchanging $c,d$,
$$
 c=\pm a,\qquad d=\pm b.
$$
\item For nonzero $a,b,c,d$,
$$
 C_{D_aD_b}=C_{D_cD_d}
 \quad\Longleftrightarrow\quad
 \{c,d\}=\{a,b\}\ \text{or}\ \{c,d\}=\{-a,-b\}.
$$
\item For nonzero $a,c$ and arbitrary $b,d$,
$$
 C_{D_aP_b}=C_{D_cP_d}
 \quad\Longleftrightarrow\quad a=c\ \text{and}\ d=\pm b.
$$
\end{enumerate}
\end{lemma}
\begin{proof}
For \textup{(i)}, the identity $P_{-a}\equiv3^{-a}P_a\pmod n$ and interchange of the factors prove sufficiency.
Suppose first that $a,b$ are nonzero and $a\ne\pm b$.
After we reduce the positions modulo $m$, the ordinary ternary expansion of the product has a one in each of the positions $0,a,b,a+b$ and zeros elsewhere.
By Lemma~\ref{lem:four-points}, a cyclic rotation of this support determines the indices up to interchange and independent changes of sign.
If $a=\pm b\ne0$, change one sign if necessary and use
$$
 P_a^2=1+2\cdot3^a+3^{2a}.
$$
The three positions are distinct, and the difference between the position of the digit two and either position of a digit one determines $a$ up to sign.
If exactly one index is zero, there are two digits equal to two, whose separation determines the other index up to sign.
If both indices are zero, the product is $4=1+3$.
The numbers of ones and twos distinguish the four cases, so a rotation cannot identify products from different cases. This proves \textup{(i)}.

For \textup{(ii)}, interchanging $a,b$ and replacing both by their negatives preserve the cyclotomic coset, since
$$
 D_{-a}D_{-b}\equiv3^{-a-b}D_aD_b\pmod n.
$$
We may choose integer representatives with $1\le a\le b$ and $a+b\le m$.
Indeed, when $a+b>m$, simultaneous negation replaces the sum by $2m-a-b<m$.
Writing $D_aD_b=1+(3^b-3^a)+3^b+(3^{a+b}-3^{b+1})$, we obtain the ordinary ternary expansion
$$
 D_aD_b=1+2\sum_{i=a}^{b-1}3^i+3^b
             +2\sum_{i=b+1}^{a+b-1}3^i.
$$
Here an empty sum is zero, and every position is less than $m$, including when $a+b=m$.
There are two ones, at $0$ and $b$, and $(b-a)+(a-1)=b-1$ twos, so counting the twos determines $b$.
The two directed distances between the ones are $b$ and $m-b$. Since $m$ is odd, only one of the two arcs in the direction of increasing positions has length $b$.
Starting at the first one on that arc, we find exactly $a-1$ zeros before the next nonzero digit, which recovers $a$ even after a rotation.
Thus the word determines the pair up to the interchange and simultaneous negation used to choose the representatives, as claimed in \textup{(ii)}.

In \textup{(iii)} we use signed ternary words to distinguish $a$ from $-a$.
Each word below has at most four nonzero positions and hence is unique by Lemma~\ref{lem:signed-words}, since $m\ge5$.
A cyclic shift of $(c_i)$ by $j$ adds $j\sum_i c_i$ to $\sum_i i c_i$ modulo $m$, so whenever $\sum_i c_i=0$ the latter sum is invariant modulo $m$.

Suppose first that $b\ne0$. After we cancel any opposite terms, the expansion
$$
 D_aP_b\equiv 3^{a+b}+3^a-3^b-1\pmod n
$$
gives a signed word $(c_i)$ with $\sum_i c_i=0$ and
$$
 \sum_i i c_i\equiv(a+b)+a-b=2a\not\equiv0\pmod m.
$$
Since $m$ is odd, the coset determines $a$.
If all four positions are distinct, the separation of the two negative positions determines $b$ up to sign.
Otherwise a cancellation occurs, which is possible precisely when $b=\pm a$, so again $b$ is determined up to sign.

When $b=0$, we have $D_aP_0=2\cdot3^a-2$, so the expansion above no longer gives a signed ternary word.
For $a=1$ and $a=-1$ we obtain $1+3$ and $-1-3^{m-1}$, respectively, and neither word has coefficient sum zero.
For $a\ne\pm1$, the four positions in
$$
 2D_a\equiv 1-3-3^a+3^{a+1}\pmod n
$$
are distinct. Here $\sum_i c_i=0$ and $\sum_i i c_i\equiv0\pmod m$.
Thus no coset with $b=0$ occurs for $b\ne0$.
If $b=d=0$, cancelling $2$ on the even residues reduces the comparison to $C_{D_a}=C_{D_c}$. The directed difference from the negative to the positive position in $D_a$ then gives $a=c$.
Conversely, if $a=c$ and $d=\pm b$, the cosets coincide since $P_{-b}\equiv3^{-b}P_b$.
\end{proof}

\begin{corollary}\label{cor:mixed-binomial}
For nonzero $z,a$ and arbitrary $b$,
$$
 C_{D_z}=C_{D_aP_b}
 \quad\Longleftrightarrow\quad b=\pm a\ \text{and}\ z=2a.
$$
\end{corollary}
\begin{proof}
Since $m$ is odd, there is a unique $u\in\Z/m\Z$ with $2u=z$.
Now $D_z=D_uP_u$, so Lemma~\ref{lem:ternary-products}\textup{(iii)} gives $a=u$ and $b=\pm u$ as necessary and sufficient conditions.
\end{proof}

\subsection{Equivalence and class counts}
\label{subsec:ternary-proof}

\begin{proof}[Proof of Theorem~\ref{thm:ternary-classes}]
By~\eqref{eq:ternary-even}, two codes in these families are equivalent exactly when their second exponents belong to the same cyclotomic coset.
Cross multiplication in~\eqref{eq:plus-family} shows that
$$
 C_{e^+_{s,t}}=C_{e^+_{u,v}}
 \quad\Longleftrightarrow\quad
 C_{P_tP_u}=C_{P_vP_s}.
$$
For the reverse implication we may cancel $P_s$ and $P_u$ in turn on the even residues as in~\eqref{eq:even-solution}, since $\gcd(P_s,n)=\gcd(P_u,n)=2$.
Of the two matchings in Lemma~\ref{lem:ternary-products}\textup{(i)}, one would require $t=\pm s$, contrary to~\eqref{eq:plus-family}.
The other is precisely $u=\pm s$ and $v=\pm t$, proving \textup{(i)}.

For the second family, $\gcd(s,m)=\gcd(u,m)=1$ implies $\gcd(D_s,n)=\gcd(D_u,n)=2$.
We apply the same cancellation to obtain
$$
 C_{e^-_{s,t}}=C_{e^-_{u,v}}
 \quad\Longleftrightarrow\quad
 C_{D_tD_u}=C_{D_vD_s}.
$$
By Lemma~\ref{lem:ternary-products}\textup{(ii)}, either
$\{t,u\}=\{v,s\}$ or $\{t,u\}=\{-v,-s\}$.
In the first case, $(u,v)=(s,t)$, since $s=t$ is excluded.
The second equality implies $(u,v)=(-s,-t)$ or $t=-s$ and $v=-u$.
In each of these cases the product cosets coincide, proving the converse in \textup{(ii)}.
When $t=-s$, the even residue $M-3^{-s}$ satisfies $(M-3^{-s})D_s\equiv D_{-s}$.
Thus $3^s e^-_{s,-s}\equiv M-1$, so all these exponents belong to $C_{M-1}$.

An equivalence between $\mathcal C^+_{s,t}$ and $\mathcal C^-_{u,v}$ would imply
$$
 C_{D_uP_t}=C_{D_vP_s}.
$$
Lemma~\ref{lem:ternary-products}\textup{(iii)} would force $u=v$, contrary to~\eqref{eq:minus-family}. Thus the two families are disjoint up to equivalence.

For the first count, $(s,t)\mapsto(t-s,t+s)$ is a bijection on $(\Z/m\Z)^2$ because its determinant is $-2$, a unit modulo $m$.
The two new coordinates must be units, so the first family has $\varphi(m)^2$ parameter pairs.
By \textup{(i)}, the equivalence classes are the orbits under independent changes of sign.
The two single sign changes each fix $\varphi(m)$ pairs, those with $s=0$ and those with $t=0$, respectively.
Changing both signs fixes no permitted pair.
Burnside's lemma yields $(\varphi(m)^2+2\varphi(m))/4$ classes.

For the second count, write $t=sk$.
There are $\varphi(m)$ choices of $s$, and the number of choices of $k$ is
$$
 \#\{k\in\Z/m\Z : \gcd(k,m)=\gcd(k-1,m)=1\}
 =m\prod_{\substack{\ell\mid m\\\ell\ \mathrm{prime}}}
       \left(1-\frac2\ell\right).
$$
For a prime power $\ell^a$, exactly $\ell^{a-1}(\ell-2)$ residues are congruent to neither zero nor one modulo $\ell$.
The displayed product follows from the Chinese remainder theorem.
The $\varphi(m)$ pairs with $t=-s$ form one class by \textup{(ii)}.
Each remaining class is represented by exactly two pairs, $(s,t)$ and $(-s,-t)$, giving the second expression in~\eqref{eq:separate-counts}.
By \textup{(iii)}, adding these counts gives the number of classes in the union.
When $m$ is prime, $\varphi(m)=m-1$ and there are $m-2$ permitted values of $k$.
Substitution gives $(3m^2-8m+9)/4$, as asserted.
\end{proof}

\subsection{Intersections with the family of Zha and Hu}

For each $h\in\Z/m\Z$, let $z_h$ be the unique even solution of
\begin{equation}\label{eq:zha-family}
 z_hP_h\equiv M+1\pmod n.
\end{equation}
Write $Z_h=\mathcal C_{3,m}(1,z_h)$ for the corresponding code.
Since $\gcd(M+1,n)=2$, the even solution has $\gcd(z_h,n)=2$ and $|C_{z_h}|=m$ by~\eqref{eq:even-solution} and~\cite[Lemma~2.1]{DingHelleseth2013}.
By Zha and Hu~\cite[Theorem~3.3]{ZhaHu2020}, the codes $Z_h$ have parameters $[n,n-2m,4]$ for every $0\le h<m$, including $h=0$.
Bao and Zou~\cite[Theorem~4.13 and Remark~4.14]{BaoZou2026} allow $M+3^t$ in place of $M+1$ for any integer $t\ge0$.

Since $3^tM\equiv M\pmod n$, the unique even solution with right-hand side $M+3^t$ is $3^tz_h$.
It belongs to $C_{z_h}$ and therefore defines the same code $Z_h$.

\begin{theorem}\label{thm:zha-intersections}
Let $m\ge5$ be odd, and let $h,u\in\Z/m\Z$.
The codes $Z_h$ and $Z_u$ are permutation-equivalent if and only if $u=\pm h$.
Thus the collection contains $(m+1)/2$ classes.
Its only common class with the first ternary family is that of $Z_0=\mathcal C^+_{1,0}$.
A class represented by $Z_h$ occurs in the second family if and only if $\gcd(h,m)=1$, in which case
$$
 Z_h=\mathcal C^-_{2h,h}.
$$
Consequently, exactly
\begin{equation}\label{eq:zha-additional}
 \frac{m-1-\varphi(m)}2
\end{equation}
classes of this collection are absent from the union counted in~\eqref{eq:ratio-count}.
\end{theorem}
\begin{proof}
By~\eqref{eq:ternary-even}, equivalence here means equality of the second defining cosets.
Cross multiplication in~\eqref{eq:zha-family} and cancellation on the even residues as in~\eqref{eq:even-solution} give
$$
 C_{z_h}=C_{z_u}
 \quad\Longleftrightarrow\quad
 C_{(M+1)P_u}=C_{(M+1)P_h}.
$$
Every $P_i$ is even, so $MP_i\equiv0\pmod n$.
The displayed equality of cosets reduces to $C_{P_u}=C_{P_h}$.
For a nonzero index $i$, the separation of the two digits equal to one in $P_i$ determines $i$ up to sign.
For index zero, $P_0$ has one digit equal to two.
It follows that $Z_h\simeq Z_u$ precisely when $u=\pm h$.
There is one class for $h=0$ and $(m-1)/2$ others.

Similarly, $Z_h\simeq\mathcal C^+_{s,t}$ is equivalent to
$$
 C_{P_s}=C_{P_tP_h}.
$$
The ternary digit sum of $P_s$ is two.
By the expansions in Lemma~\ref{lem:ternary-products}\textup{(i)}, a product $P_tP_h$ has digit sum four unless $t=h=0$.
In that case it is $4=P_1$, so $s=\pm1$.
Conversely, multiply $2z_0\equiv M+1$ by two to obtain $4z_0\equiv2$.
By uniqueness of the even solution, $z_0=e^+_{1,0}$.

The condition $Z_h\simeq\mathcal C^-_{s,t}$ is equivalent to
$$
 C_{D_s}=C_{D_tP_h}.
$$
By Corollary~\ref{cor:mixed-binomial}, $h=\pm t$ and $s=2t$.
In particular, $h$ must be coprime to $m$.
Conversely, if $\gcd(h,m)=1$, multiply~\eqref{eq:zha-family} by $D_h$.
Using $MD_h\equiv0\pmod n$, we obtain
$$
 z_hD_{2h}\equiv D_h\pmod n.
$$
The pair $(2h,h)$ satisfies~\eqref{eq:minus-family}, and uniqueness of the even solution implies $z_h=e^-_{2h,h}$.
Among the $(m+1)/2$ classes, one belongs to the first family and $\varphi(m)/2$ belong to the second.
These classes are disjoint by Theorem~\ref{thm:ternary-classes}\textup{(iii)}.
The remaining $(m+1)/2-1-\varphi(m)/2$ classes give~\eqref{eq:zha-additional}, completing the proof.
\end{proof}

The family of Zha and Hu contributes new classes exactly when $m$ is composite, one for each pair $\{\pm h\}$ with $h\ne0$ and $\gcd(h,m)>1$.
For $m=9$, the two Wang--Wu families have $12$ and $7$ classes, respectively, and $Z_3=Z_6$ represents the only additional class.

Put $r=(m+1)/2$. Since $2r\equiv1\pmod m$ and $r\not\equiv\pm1\pmod m$, Theorem~\ref{thm:zha-intersections} places $Z_r$ and $Z_1$ in distinct classes of the second Wang--Wu family.
The two exponents of Dobbertin et al.~\cite[Theorems~2.1 and~2.2]{DobbertinEtAl2003}, denoted by $d_A$ and $d_B$ in~\cite[Eq.~(24) and Lemma~6.5]{Fan2026}, are even and satisfy
$$
 d_A\equiv\frac{3^r-1}{2}\pmod M,\qquad
 d_B\equiv\frac{3^{m+1}-1}{8}\pmod M.
$$
Multiplying by the even integers $P_r=3^r+1$ and $P_1=4$, respectively, we obtain
$$
 d_A P_r\equiv d_B P_1\equiv\frac{3^{m+1}-1}{2}\equiv M+1\pmod n,
$$
so $d_A=z_r$ and $d_B=z_1$ by uniqueness in~\eqref{eq:zha-family} (see also~\cite[Remark~4.15]{BaoZou2026}).
Fan showed that these exponents lie in distinct cyclotomic cosets, yet the corresponding power functions have the same differential spectrum~\cite[Proposition~6.2 and Theorem~6.1]{Fan2026}.

\section{Binary defining exponents of weight one or two}
\label{sec:binary}

\subsection{Defining cosets and equivalence classes}

In this subsection and the next, $m\ge5$ is odd and $n=2^m-1$.
Congruences between defining exponents are modulo $n$, and all equalities between indices are in $\Z/m\Z$.
We now write $C_a$ for the binary cyclotomic coset of $a$ modulo $n$.
Since multiplication by two rotates the binary digits, the binary weight of a residue depends only on its coset.
For $u\in\Z/m\Z$, put
$$
 g_u=1+2^u\qquad\text{in }\Z/n\Z.
$$
Here $g_0=2$, so $C_{g_0}=C_1$, and for $u\ne0$ the exponent $g_u$ has binary weight two.
Every weight-two coset is represented in this way, and
\begin{equation}\label{eq:binary-cosets}
 C_{g_u}=C_{g_v}\quad\Longleftrightarrow\quad v=\pm u.
\end{equation}
For $u,v\ne0$, this follows by comparing the supports $\{0,u\}$ and $\{0,v\}$ up to translation.
Since $m$ is odd, every $g_u$ is a unit modulo $n$ (see~\cite[Lemma~2.5]{BaoZou2026} for $u\ne0$).
There are therefore $(m+1)/2$ nonzero cosets of binary weight at most two, each of size $m$.

\begin{theorem}\label{thm:binary-all}
Let $m\ge5$ be odd.
Consider the binary cyclic codes of length $2^m-1$ whose defining sets are unions of two distinct nonzero cyclotomic cosets of binary weight at most two.
The only pair of distinct permutation-equivalent codes in this collection is
$$
 \mathcal C_{2,m}(1,3)\qquad\text{and}\qquad \mathcal C_{2,m}(3,9).
$$
The collection has exactly $(m^2-9)/8$ permutation-equivalence classes.
The subcollection with two weight-two defining cosets has $(m-1)(m-3)/8$ classes, and distinct codes in that subcollection are inequivalent.
\end{theorem}

If exactly one of the two defining sets contains $C_1$, then by Corollary~\ref{cor:product} equivalence requires two exponents of binary weight two to have a product of the same weight.

\begin{lemma}\label{lem:binary-products}
Let $u,v$ be nonzero modulo $m$.
If $u\ne\pm v$, then $g_ug_v$ has binary weight four and support $\{0,u,v,u+v\}$.
If $u=\pm v$, its binary weight is two when $u=\pm1$, and three otherwise.
In the weight-two case, $g_ug_v\in C_{g_3}$.
\end{lemma}
\begin{proof}
If $u\ne\pm v$, the positions $0,u,v,u+v$ in the expansion of $g_ug_v$ are distinct modulo $m$ and, since $m\ge5$, do not exhaust the digit positions.
If $u=\pm v$, the identity $g_{-u}\equiv2^{-u}g_u$ reduces the calculation to
$$
 g_u^2\equiv1+2^{u+1}+2^{2u}\pmod n.
$$
Since $m$ is odd, the three positions are distinct unless $u=\pm1$.
For $u=1$ a single carry gives $g_1^2=9=g_3$, and the case $u=-1$ is a rotation of the same word.
\end{proof}

\begin{proof}[Proof of Theorem~\ref{thm:binary-all}]
First compare $\mathcal C_{2,m}(g_u,g_v)$ and $\mathcal C_{2,m}(g_s,g_t)$ when all four indices are nonzero, with $u\ne\pm v$ and $s\ne\pm t$.
By~\eqref{eq:products}, after a possible interchange of $s$ and $t$, equivalence implies
\begin{equation}\label{eq:binary-product-compare}
 g_vg_s\equiv2^jg_ug_t\pmod n.
\end{equation}
If exactly one of $v=\pm s$ and $u=\pm t$ holds, the two sides of~\eqref{eq:binary-product-compare} have different weights by Lemma~\ref{lem:binary-products}.
If both hold, the two defining sets coincide.
It remains to consider the case in which neither holds, when both products have weight four and their supports are translates.
Lemma~\ref{lem:four-points} gives either $u=\pm v$ and $s=\pm t$, or $s=\pm u$ and $t=\pm v$.
The first matching would identify the two defining cosets in each code, so the second holds and the defining sets again coincide.

Next compare $\mathcal C_{2,m}(1,g_r)$ and $\mathcal C_{2,m}(1,g_s)$, with $r,s\ne0$.
If the codes are equivalent, Proposition~\ref{prop:criterion} gives $g_s\in C_{g_r}$ or $g_rg_s\in C_1$.
The product has weight at least two by Lemma~\ref{lem:binary-products}, so only $g_s\in C_{g_r}$ is possible and the two codes again coincide.

Finally, compare $\mathcal C_{2,m}(1,g_r)$ with $\mathcal C_{2,m}(g_s,g_t)$, where $r,s,t\ne0$ and $s\ne\pm t$.
By Corollary~\ref{cor:product}, equivalence requires
$$
 g_rg_s\equiv2^jg_t\pmod n
 \qquad\text{or}\qquad
 g_rg_t\equiv2^jg_s\pmod n.
$$
A product on the left must have weight two, so Lemma~\ref{lem:binary-products} shows that both its indices are $\pm1$ and that its coset is $C_{g_3}$.
The resulting defining sets are therefore those of $\mathcal C_{2,m}(1,3)$ and $\mathcal C_{2,m}(3,9)$.
Conversely,
$$
 \mu_3\bigl(\mathcal C_{2,m}(3,9)\bigr)=\mathcal C_{2,m}(1,3).
$$
The two codes are distinct because only the defining set of $\mathcal C_{2,m}(1,3)$ contains the weight-one coset.
The cosets $C_3$ and $C_9$ are distinct by~\eqref{eq:binary-cosets}, since $3\not\equiv\pm1\pmod m$.

It follows that there are $\binom{(m+1)/2}{2}-1=(m^2-9)/8$ classes in the full collection and $\binom{(m-1)/2}{2}=(m-1)(m-3)/8$ in the subcollection with two weight-two cosets.
\end{proof}

\subsection{Ratios of weight-two exponents}

For nonzero $u,v\in\Z/m\Z$ with $u\ne\pm v$, let $d_{u,v}$ be the least positive residue of $g_vg_u^{-1}$ modulo $n$, and define
$$
 f_{u,v}(x)=x^{d_{u,v}}\qquad(x\in\F_{2^m}).
$$
Each $f_{u,v}$ is a permutation since $g_u$ and $g_v$ are units.
Any two weight-two exponents from distinct cosets have the form $a=2^ig_u$ and $b=2^jg_v$ modulo $n$.
Then $ba^{-1}\equiv2^{j-i}d_{u,v}$, so the corresponding power function is CCZ-equivalent to $f_{u,v}$ by~\eqref{eq:dempwolff}.

\begin{corollary}\label{cor:ratio-ccz}
Let $u,v,s,t$ be nonzero modulo $m$, with $u\ne\pm v$ and $s\ne\pm t$.
The power permutations $f_{u,v}$ and $f_{s,t}$ are CCZ-equivalent if and only if, after possibly interchanging $s,t$,
$$
 s=\pm u,\qquad t=\pm v.
$$
As $u,v$ vary, the permutations $f_{u,v}$ form exactly $(m-1)(m-3)/8$ CCZ-equivalence classes.
\end{corollary}
\begin{proof}
Since $C_{g_u}\ne C_{g_v}$, we have $C_{d_{u,v}}\ne C_1$.
By~\eqref{eq:normalization} and Proposition~\ref{prop:criterion}, $f_{u,v}$ and $f_{s,t}$ are CCZ-equivalent precisely when
$\mathcal C_{2,m}(g_u,g_v)\simeq\mathcal C_{2,m}(g_s,g_t)$.
By Theorem~\ref{thm:binary-all}, this holds if and only if the two unordered pairs of cosets coincide, which gives the stated conditions by~\eqref{eq:binary-cosets}.
The count is the one for two weight-two cosets in Theorem~\ref{thm:binary-all}.
\end{proof}

For $1\le r<m$ with $\gcd(r,m)=1$, the Gold and Kasami--Welch APN exponents are $2^r+1$ and $2^{2r}-2^r+1$, respectively~\cite[Section~2]{Yoshiara2016}.
The codes associated with the Gold power functions occur in Theorem~\ref{thm:binary-all} as $\mathcal C_{2,m}(1,g_r)$.
The classical identity
$$
 (2^{2r}-2^r+1)(2^r+1)=2^{3r}+1
$$
gives $2^{2r}-2^r+1\equiv d_{r,3r}\pmod n$.
For the use of this representation in Dobbertin's proof of Kasami's theorem~\cite{Dobbertin1999}, see~\cite[Section~II]{BudaghyanEtAl2022}.
Here $3r\ne0,\pm r$ modulo $m$, since $r$ is coprime to $m$ and $m\ge5$.
Corollary~\ref{cor:ratio-ccz} imposes no coprimality condition on either index.

\subsection{The Boston--McGuire codes}

We now allow any extension degree $m\ge5$ and put $n=2^m-1$.
Boston and McGuire proved that $\mathcal C_{2,m}(1,11)$ and $\mathcal C_{2,m}(3,5)$ have the same weight distribution for odd $m$~\cite[Theorem~6]{BostonMcGuire2010}.
They observed equivalence in degrees five and seven, checked inequivalence in degree nine, and conjectured inequivalence in all degrees at least nine~\cite[Section~6]{BostonMcGuire2010}.
For odd $m$, the second code corresponds to the decimation $5/3$ studied by Johansen and Helleseth~\cite{JohansenHelleseth2009}, where division is taken modulo $2^m-1$.

\begin{corollary}\label{cor:boston-mcguire}
For every integer $m\ge5$,
$$
 \mathcal C_{2,m}(1,11)\simeq \mathcal C_{2,m}(3,5)
 \quad\Longleftrightarrow\quad m\in\{5,7\}.
$$
\end{corollary}
\begin{proof}
Suppose first that $m\ge7$ is odd, so that $3$ is a unit modulo $n$.
We use $\mu_{3^{-1}}$ to multiply the defining exponents by $3$, and since $3\cdot11=1+2^5$ we obtain
$$
 \mathcal C_{2,m}(1,11)\simeq \mathcal C_{2,m}(3,33)
     =\mathcal C_{2,m}(g_1,g_5),
 \qquad \mathcal C_{2,m}(3,5)=\mathcal C_{2,m}(g_1,g_2).
$$
In each of the pairs $(3,33)$ and $(3,5)$, the exponents have weight two and lie in distinct cyclotomic cosets.
By Theorem~\ref{thm:binary-all}, equivalence holds if and only if $C_{g_5}=C_{g_2}$.
Equation~\eqref{eq:binary-cosets} expresses this condition as $5\equiv\pm2\pmod m$, which holds in the stated range only for $m=7$.
In this case the multiplier is $\mu_{85}$, since $85^{-1}\equiv3\pmod{127}$ and $33\equiv5\cdot2^5\pmod{127}$.

When $m=5$, the residue of $33$ modulo $31$ is $2$ and has weight one, so we multiply the defining exponents by $5$ instead.
Since $25^{-1}\equiv5\pmod{31}$ and $55\equiv3\cdot2^3\pmod{31}$, the multiplier $\mu_{25}$ sends $\mathcal C_{2,5}(1,11)$ to $\mathcal C_{2,5}(3,5)$.

For even $m\ge6$ we have $3\mid n$, so we compare the numbers of words of weight three in the two codes.
These are given by Theorems~5 and~3 of Boston and McGuire~\cite{BostonMcGuire2010}, respectively.
$$
 \begin{array}{c|cc}
     & \mathcal C_{2,m}(1,11) & \mathcal C_{2,m}(3,5)\\
 \hline
    3\nmid m & n/3 & 0\\
    3\mid m & 4n/3 & n
 \end{array}
$$
In either case the first code has $n/3$ more words of weight three than the second, so the codes are inequivalent.
\end{proof}

\section{Conclusion}

For every odd extension degree $m\ge5$, we have classified the two families of Wang and Wu under the index conditions of Zhao, Luo and Sun and shown that they have no permutation-equivalence class in common.
The classes of Zha and Hu outside their union are precisely those represented by $Z_h$ with $h\ne0$ and $\gcd(h,m)>1$, one for each pair $\{h,-h\}$.

In the same range of degrees, the only distinct equivalent binary codes in our collection are $\mathcal C_{2,m}(1,3)$ and $\mathcal C_{2,m}(3,9)$.
For two defining exponents of weight two, the unordered pair of cyclotomic cosets determines both the code and the CCZ-equivalence class of the corresponding power permutation.

Corollary~\ref{cor:boston-mcguire} shows that for $m\ge5$ the two codes studied by Boston and McGuire are equivalent precisely in degrees five and seven.
For every odd $m\ge9$ they are therefore inequivalent and, by~\cite[Theorem~6]{BostonMcGuire2010}, have the same weight distribution.

This distinction has an interpretation in terms of periodic correlation.
For such $m$, put $n=2^m-1$ and consider the binary sequences
$s_i^{(a,b)}=\operatorname{Tr}_{\F_{2^m}/\F_2}(\alpha^{ai}+\alpha^{bi})$ for $(a,b)=(1,11)$ and $(3,5)$.
The orders of $2$ modulo $3$, $5$ and $11$ are $2$, $4$ and $10$, respectively, so for odd $m$ all four exponents are units modulo $n$ and their cyclotomic cosets have size $m$.
Moreover, $C_1\ne C_{11}$ by binary weight and $C_3\ne C_5$ by~\eqref{eq:binary-cosets}, so both trace representations are minimal.
By~\cite{SotoFullPeaks}, a set of shifts $J\subseteq\Z/n\Z$ gives a \emph{full peak}, that is,
$$
 \left|\sum_{i\in\Z/n\Z}(-1)^{\sum_{j\in J}s_{i+j}^{(a,b)}}\right|=n,
$$
if and only if the binary word with support $J$ belongs to $\mathcal C_{2,m}(a,b)$.
Since this word has weight $|J|$, the two sequences have the same number of full peaks at each order, although no single permutation of the shifts identifies the two collections of supports.

\section*{Statements and Declarations}

\subsection*{Ethics approval and consent to participate}
Not applicable.

\subsection*{Consent for publication}
Not applicable.

\subsection*{Availability of data and materials}
No datasets were generated or analyzed during the current study.

\subsection*{Competing interests}
The author declares no competing interests.

\subsection*{Authors' contributions}
The author conducted the research and wrote the manuscript.

\subsection*{Acknowledgements}
This work was partially supported by the BONITO project (Boolean Functions Meet Combinatorics, PCI2024-155063-2), funded by MICIU/AEI/10.13039/\allowbreak{}501100011033.

\subsection*{AI Disclosure}
Most of this work was developed and written without the use of
generative AI. The author used ChatGPT for manuscript revision,
finding typos and checking mathematical arguments. The author
takes full responsibility for the final manuscript.

\subsection*{Authors' information}
Not applicable.

\end{document}